\documentclass[aps,prl,reprint,floatfix,superscriptaddress,amsmath,amssymb]{revtex4-2}
\usepackage{graphicx}
\usepackage{float}
\usepackage{dcolumn}
\usepackage{bm}
\usepackage[colorlinks=true,allcolors=blue]{hyperref}
\usepackage{amsmath,amssymb,mathrsfs}
\usepackage{esint}

\newcommand{\bnab}{\bm{\nabla}}
\newcommand{\bfb}{\bm{B}}
\newcommand{\bfu}{\bm{u}}

\newcommand{\M}{\mathcal{M}}

\graphicspath{figures/}

\begin{document}

\preprint{APS/123-QED}

\title{The density spectrum does not trace the cascade in magnetized turbulence}

\author{Ish Kaul}
\email{ikaul@ucsb.edu}
\affiliation{Department of Physics, University of California, Santa Barbara, CA 93106, USA}

\author{James R. Beattie}
\email{beattie@ias.edu}
\thanks{NASA Hubble Fellow}
\affiliation{School of Natural Sciences, Institute for Advanced Study, 1 Einstein Drive, Princeton, NJ 08540, USA
}
\author{S. Peng Oh}
\affiliation{Department of Physics, University of California, Santa Barbara, CA 93106, USA}

\date{\today}

\begin{abstract}
The density spectrum of a turbulent plasma is widely used to infer how turbulence transfers energy across scales. We derive density variance transfer functions and apply them to an exhaustive ensemble of 65 simulations of magnetic turbulence driven on large scales. Compression generates density fluctuations at every scale we probe, even in subsonic flows. At Mach 2--3, compression of existing fluctuations becomes dominant, explaining why density spectra flatten as the Mach number increases. Density spectra alone therefore cannot uniquely reveal where turbulence is driven or dissipated.
\end{abstract}
\maketitle
\section*{Introduction}\label{sec:level1}
\vspace{-1em}
    Power-law spectra are widely treated as signatures of turbulent cascades. A spectrum measures how fluctuation variance is distributed across scales, but interpreting its exponent requires understanding how those fluctuations are generated and transferred \citep{Lithwick2001_compressibleMHD}. This distinction is especially important for the plasma density, one of the most accessible probes of turbulence in astrophysical and space plasmas through astronomical observations and spacecraft measurements \citep{Elmegreen2004,goldstein1995,Bandyopadhyay2025_MMS,Zhao2025_PSP_density}. For density fluctuations $\delta\rho/\rho_0\equiv\rho/\rho_0-1$, we write the shell-integrated spectrum as $P_{\rho/\rho_0-1}(k)\propto k^{\alpha_\rho}$, where $k$ is the wavenumber and $\rho_0$ the mean density \citep{Konstandin2016}. Increasing $\alpha_\rho$ places more variance at small scales relative to large scales.

\begin{figure*}[t]
    \centering
    \includegraphics[width=\textwidth]{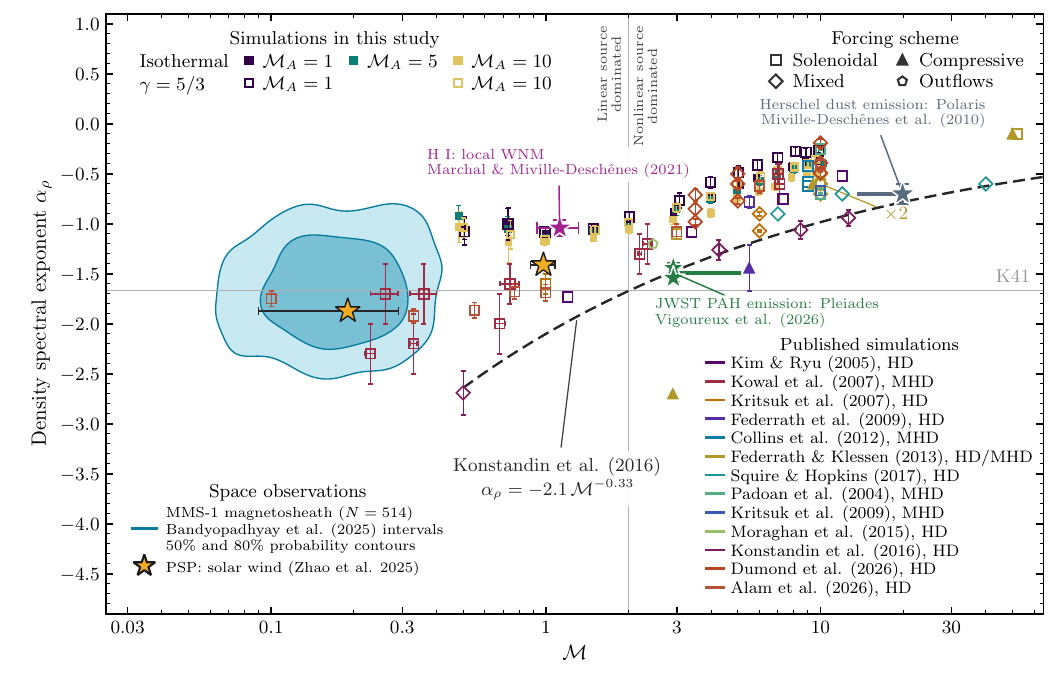}
    \vspace{-4em}    
    \caption{\textbf{Density spectra flatten with increasing sonic Mach number in supersonic turbulence.} Filled and open squares show our 39 isothermal ($\mathcal M_A=1,5,10$) and 26 globally cooled $\gamma=5/3$ ($\mathcal M_A=1,10$) MHD simulations, respectively. All use solenoidal driving. We fit the mean density-contrast spectrum at 12 logarithmically spaced transfer-shell edges ($4\leq kL<30$) for target $\mathcal M\geq1$ and at five ($4.76\lesssim kL\lesssim9.51$) for targets $\mathcal M=0.5,0.75$. Horizontal positions give the measured time-averaged $\mathcal M$. Vertical bars show the standard deviation of the 50 snapshot indices. Other simulation symbols identify the forcing scheme and published studies. The dashed curve is $\alpha_\rho=-2.1\mathcal M^{-0.33}$ \citep{Konstandin2016}, extended above the published Mach range. Grey lines mark $\alpha_\rho=-5/3$ and the division at $\mathcal M=2$ between linear-source-dominated and nonlinear-source-dominated regimes. Blue contours enclose $50\%$ and $80\%$ of the estimated probability in $(\log_{10}\M,\alpha_\rho)$ for our \hyperref[sec:mms_spectra]{514 MMS-1 fits} and the corresponding catalogue Mach numbers \citep{Bandyopadhyay2025_MMS,Bandyopadhyay2025_MMS_data}. Stars show PSP solar-wind measurements \citep{Zhao2025_PSP_density}, local WNM H I \citep{Marchal2021_wnm_turbulence}, Pleiades PAH emission \citep{2026A&A...707A.374V}, and Polaris dust emission \citep{Miville2010}. Horizontal segments for the Pleiades and Polaris span alternative estimates of $\mathcal M$. Simulation sources, spectral conversions, Mach calculations, and uncertainty conventions are given in the \hyperref[sec:published_simulation_comparison]{Supplemental Material}.}
    \vspace{-1em}
    \label{fig:alpha_rho}
\end{figure*}

    Interstellar electron-density measurements provide one example, recovering an approximately Kolmogorov spectrum, $\alpha_\rho=-5/3$, over many decades in scale \citep{Armstrong1995_power_law,Chepurnov2010}. This scaling is not, however, universal. Simulations of supersonic hydrodynamic and magnetohydrodynamic turbulence show progressively shallower density spectra as the sonic Mach number increases \citep{Kim2005,Kowal2007,Konstandin2016,dumond2026}. We show this in \autoref{fig:alpha_rho}, where we compare observed and simulated spectral indices as a function of $\M=u_0/c_s$, with rms turbulent velocity $u_0$ and reference sound speed $c_s$. In Earth's magnetosheath, we measure a median $\alpha_\rho=-1.69$ in 514 Magnetospheric Multiscale (MMS) intervals spanning $0.046\lesssim\M\lesssim0.56$ \citep{Bandyopadhyay2025_MMS,Bandyopadhyay2025_MMS_data}. Near the Sun, Parker Solar Probe (PSP) measures indices $-1.87$ and $-1.41$ for $\mathcal M\in[0.09,0.29]$ and $[0.88,1.08]$, respectively \citep{Zhao2025_PSP_density}. JWST infrared imaging of the Pleiades and Herschel dust-emission maps of Polaris probe cold interstellar gas, with inferred shell-integrated indices $\alpha_\rho\simeq-1.5$ and $-0.7$, respectively \citep{2026A&A...707A.374V,Miville2010}. The numerical trend is summarized by the empirical relation $\alpha_\rho\simeq-2.1\mathcal M^{-0.33}$ \citep{Konstandin2016}. The spectral index alone does not reveal whether this flattening comes from changes in cascade transfer or direct production of density variance.

    Resolving this ambiguity requires the density-variance budget. Passive mixing assumes a scale-independent density-variance flux, $\Pi_{\rm cascade}(k)\simeq\mathrm{const}$, linking the spectrum to the cascade time $\tau_{\rm nl}(k)$ \citep{Lithwick2001_compressibleMHD}. Compression supplies a source $\mathcal S_c(k)$, giving $d\Pi_{\rm cascade}/dk\simeq\mathcal S_c(k)$ in statistically steady ranges with negligible dissipation. We identify linear source-dominated ($\mathcal M\lesssim2$) and nonlinear source-dominated ($\mathcal M\gtrsim2$) regimes in \autoref{fig:alpha_rho}, with the nonlinear source increasingly controlling $\alpha_\rho$ on the latter branch.

    In this Letter, we derive this budget from the continuity equation, separating cascade transfers from sources. We apply it to 65 solenoidally driven MHD simulations spanning $0.5\leq\M\leq10$. The mean-field Alfv\'en Mach number $\M_A=u_0/v_{A,0}$ takes values $1,5,10$ in the 39 isothermal runs and $1,10$ in the 26 globally cooled runs ($\gamma=5/3$), where $v_{A,0}$ is the mean-field Alfv\'en speed. We quantify source and cascade contributions across $(\mathcal M,\mathcal M_A)$ and identify strong shocks whose density-variance production is broadband in $k$. For $\mathcal M,\mathcal M_A\gtrsim1$, we derive and test a relation for $\alpha_\rho$ in terms of $\mathcal S_c(k)$, the cascade fluxes, and $\tau_{\rm nl}(k)$. This analysis shows that, even at $\mathcal M\sim1$, the density spectrum departs fundamentally from the constant-flux Kolmogorov picture: compressive production spans the inertial range and balances the inertial-flux divergence at each $k$. Observed $\alpha_\rho$ therefore reflects this balance between production and transfer, substantially changing how we interpret density spectra observations and how they constrain the underlying turbulence.

\vspace{-1em}
\section{\label{sec:theory}Spectral density transfer theory}
\vspace{-1em}
    In this section, we distinguish density variance transferred between scales from variance generated by compression. We apply the shell-to-shell formalism for the momentum and induction equations \citep{Dar2001_energy_transfer,Alexakis2005_shell_to_shell,Mininni2005_transfer_functions,Grete2017_shell_models_for_CMHD} to the continuity equation, $\partial_t\rho+\bnab\cdot(\rho\bfu)=0$ (see \hyperref[sec:transfer_derivation]{End Matter, ``Derivation of density transfer functions''}). In a periodic domain, we write $\rho=\rho_0+\delta\rho$, with conserved mean $\rho_0$, and $\bfu=\bfu^s+\bfu^c$, where $\bnab\cdot\bfu^s=0$ and $\bnab\times\bfu^c=0$. Decomposing $\delta\rho$ into nonoverlapping Fourier shells $\delta\rho_K$, we obtain the dynamical evolution of the density power $P_K=\frac12\int dV\,\delta\rho_K^2$ in each shell $K>0$,
    \begin{equation}
        \begin{aligned}
        \frac{dP_K}{dt}&=\sum_{Q>0}\left[T_{\rho\rho}^{a_s}(Q,K)+A_{\rho\rho}^{c}(Q,K)\right]\\
        &\quad+S_{\rho\rho}^{c}(K)+\mathcal D_K.
        \end{aligned}
        \label{eq:shell_power_evolution}
    \end{equation}
    The solenoidal and compressive transfers, $T_{\rho\rho}^{a_s}$ and $A_{\rho\rho}^{c}$ [\autoref{eq:T_as} and \autoref{eq:antisymmetric_compressive_transfer}], are antisymmetric under exchange of donor shell $Q$ and receiver shell $K$ (\autoref{fig:transfer_functions}). Each therefore redistributes density variance without changing its total. The numerical dissipation term $\mathcal D_K$ is negative for a loss.

    Compressive motions also create or destroy variance through $S_{\rho\rho}^{c}(K)=\int dV\,s_{c,K}$, where
    \begin{equation}
        s_{c,K}=-\bigl[\underbrace{\rho_0\delta\rho_K}_{\rm linear}
        +\underbrace{\tfrac12\delta\rho_K\delta\rho}_{\rm nonlinear}\bigr]\bnab\cdot\bfu^c.
        \label{eq:band_limited_source}
    \end{equation}
    Compression of the mean density ($Q=0$) gives the term linear in $\delta\rho$ [\autoref{eq:L_K}]. Compression of existing density fluctuations gives the symmetric, nonlinear source [\autoref{eq:nonlinear_compressive_source} and \autoref{eq:total_compressive_source}].

    By antisymmetry, exchanges among shells above $k$ cancel. Summing \autoref{eq:shell_power_evolution} over $K>k$ gives
    \begin{equation}
        \frac{dP_{>k}}{dt}=\Pi_{\rm cascade}(k)+S_{c,>k}+\mathcal{D}_{>k}.
        \label{eqn:steady_state_eqn_kc}
    \end{equation}
    The subscript $>k$ denotes the corresponding shell sums. The cascade flux $\Pi_{\rm cascade}=\Pi_{a_s}+\Pi_{A_c}$ sums the solenoidal and compressive transfers over $0<Q\leq k<K$ and is positive toward smaller scales (definitions in \hyperref[eq:cascade_flux_definition]{End Matter}). This framework allows us, for the first time, to isolate the contributions of the cascade and source to the $\M$-dependent spectral flattening in \autoref{fig:alpha_rho}.

\vspace{-2em}
 \section*{Numerical simulations}\label{sec:method}
\vspace{-1em}
    We measure the density-variance budget in $65$ simulations of driven MHD turbulence at $576^3$ resolution in triply periodic domains of side $L$, using a modified \textsc{flash} code \citep{Fryxell2000,Dubey2008}. We vary the sonic and mean-field Alfv\'en Mach numbers, $\M=u_0/c_s$ and $\M_A=u_0/v_{A,0}$, where $u_0$ is the turbulent rms velocity, $c_s$ the reference sound speed, and $v_{A,0}=B_0/\sqrt{\mu_0\rho_0}$. Our 39 isothermal simulations span 13 sonic Mach targets, $0.5\leq\M\leq10$, at $\M_A=1,5,10$. To test the dependence on the equation of state, we repeat all 13 targets at $\M_A=1,10$ in 26 globally cooled simulations of a $\gamma=5/3$ plasma, allowing independent entropy fluctuations. We drive all simulations with solenoidal Ornstein--Uhlenbeck forcing at $\ell_0=L/2$ \citep{Federrath2010_solendoidal_versus_compressive,Federrath2022_turbulence_driving_module} and analyze 50 statistically stationary snapshots per simulation (\hyperref[sec:numerical_setup]{End Matter}). We compare our simulations with published spectra spanning a range of driving mechanisms and plasma conditions, interstellar and solar-wind observations, and our fits to MMS-1 density spectra (\autoref{fig:alpha_rho} and \hyperref[sec:published_simulation_comparison]{Supplemental Material}~\citep{SupplementalMaterial}).

\vspace{-1em}
\section*{Results}\label{sec:results}
\vspace{-1em}
    The density spectrum becomes progressively shallower with increasing $\mathcal M$, irrespective of the equation of state (\autoref{fig:alpha_rho}, see \hyperref[sec:adiabatic_sims]{End Matter} for differences in $\alpha_\rho$). This flattening, consistent with previous hydrodynamic \citep{Kim2005,Konstandin2016,dumond2026} and MHD \citep{Kowal2007} simulations, is particularly pronounced above $\mathcal M\simeq2$. Across all $\mathcal M_A$, we find $\alpha_\rho\simeq-1$ at $\mathcal M=2$, increasing to $\alpha_\rho>-0.5$ at $\mathcal M=10$. The dependence on $\mathcal M_A$ is comparatively weak at high $\mathcal M$. To establish the dynamical origin of this common trend, we examine the scale-dependent balance between source and cascade fluxes.
    
\begin{figure}[t]
    \centering
    \includegraphics[width=\linewidth]{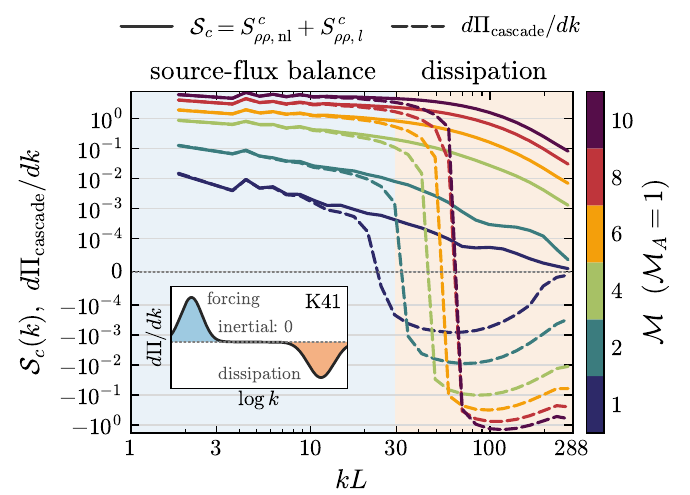}
    \vspace{0em}
    \caption{\textbf{The forward cascade flux grows towards smaller scales.} Solid and dashed curves show the total source $\mathcal S_c(k)$ and $d\Pi_{\rm cascade}/dk$, respectively, for six isothermal runs at $\M_A=1$, colored by $\M$. Blue and orange shading indicate the approximate ranges of source--cascade balance (\autoref{eq:inertial_flux_source}) and numerical dissipation. The inset shows the constant-flux Kolmogorov limit.}
    \label{fig:source_div_flux_vs_k}
\end{figure}

    At wavenumbers where local dissipation is negligible, differentiating the statistically steady budget in \autoref{eqn:steady_state_eqn_kc} gives
    \begin{equation}
        \frac{d\Pi_{\rm cascade}}{dk}\simeq\mathcal S_c(k),
        \qquad
        \mathcal S_c(k)\equiv-\frac{dS_{c,>k}}{dk}.
        \label{eq:inertial_flux_source}
    \end{equation}
    \autoref{fig:source_div_flux_vs_k} shows that $\mathcal S_c(k)>0$ well beyond the driving band. Each shell transfers more density variance to smaller scales than it receives from larger scales. Compression supplies the difference. This balance holds at all three $\M_A$ and spans a shorter range of $k$ near $\M=1$ (\autoref{fig:source_flux_balance_all}).

\begin{figure}
    \centering
    \includegraphics[width=\linewidth]{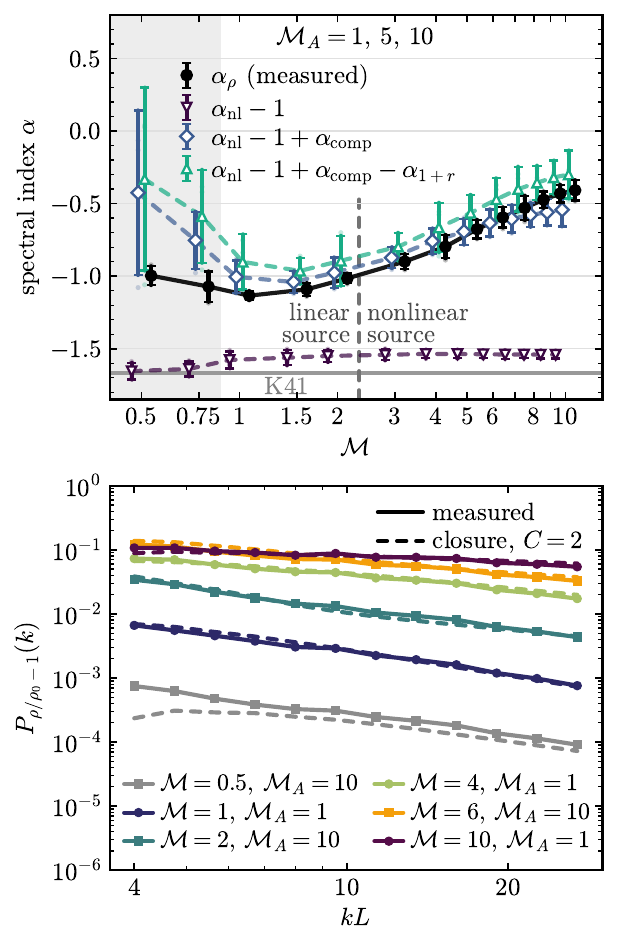}
    \vspace{-3em}
    \caption{\textbf{The source accounts for most of the Mach-dependent flattening.} \textit{Top.} Black circles show the measured $\alpha_\rho$ in the isothermal simulations. Downward triangles show $\alpha_{\rm nl}-1$. Diamonds add the source term $\alpha_{\rm comp}$ and upward triangles include the flux-ratio correction $-\alpha_{1+r}$ (\autoref{eq:density_slope_prediction}). Faint points show individual runs. Large symbols and error bars give the mean and sample standard deviation across $\M_A=1,5,10$ at each target $\M$. The two subsonic targets (gray band) are shown for comparison only. The horizontal gray line marks $\alpha_\rho=-5/3$ and the vertical dashed line marks the transition at $\M\simeq2$--$3$. \textit{Bottom.} Measured spectra (solid) and reconstructions from \autoref{eq:density_spectrum_cascade} with $C=2$ (dashed).}
    \label{fig:density_slope_balance}
\end{figure}

    \textit{Predicting spectral flattening---}To relate the growth of $\Pi_{\rm cascade}(k)$ to $\alpha_\rho$, we model the solenoidal cascade flux as $|\Pi_{a_s}|\sim kP_{\rho/\rho_0-1}/\tau_{\rm nl}$, the density variance per logarithmic interval in $k$ divided by the nonlinear transfer time. With $r(k)\equiv\Pi_{A_c}(k)/\Pi_{a_s}(k)$ the ratio of compressible to solenoidal cascade fluxes, \autoref{eq:cascade_flux_definition} gives
    \begin{equation}
        P_{\rho/\rho_0-1}(k)\simeq C
        \frac{|\Pi_{\rm cascade}(k)|\tau_{\rm nl}(k)}
        {k|1+r(k)|},
        \label{eq:density_spectrum_cascade}
    \end{equation}
    where $C$ is independent of $k$. We estimate $\tau_{\rm nl}$ from the velocity spectrum \citep{beattie2025},
    \begin{equation}
        \tau_{\rm nl}(k)=
        \left[k\sqrt{\sum_{j\geq i}P_v(k_j)}\right]^{-1},
        \qquad k_i=k,
        \label{eq:density_nonlinear_time}
    \end{equation}
    where $P_v(k_j)$ is the velocity power in shell $j$. We use $C=2$ for all reconstructions (\autoref{fig:density_slope_balance}, bottom, and \autoref{fig:density_spectrum_reconstruction}). This normalization drops out of $\alpha_\rho$.

\begin{figure}
    \centering
    \includegraphics[width=\linewidth]{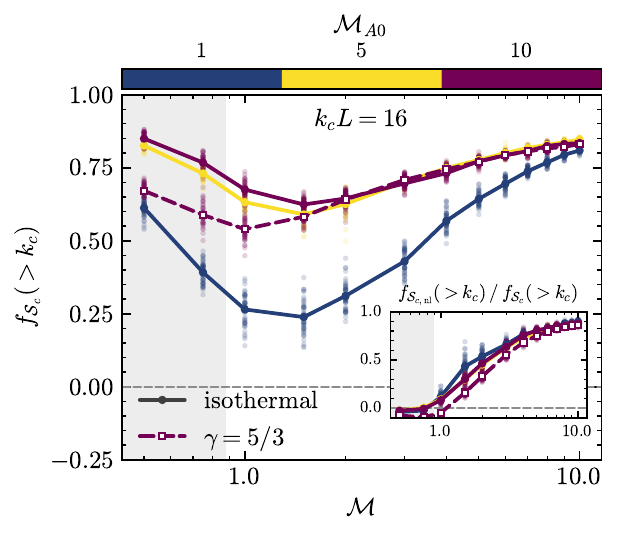}
    \vspace{-3em}
    \caption{\textbf{The nonlinear source overtakes the linear source at $\M\simeq2$--$3$.} \textit{Main panel.} Normalized source flux $\langle f_{S_c}\rangle$ (\autoref{eq:f_Sc}) at $k_cL=16$. \textit{Inset.} Nonlinear contribution to the total source, $\langle f_{S_c,\mathrm{nl}}\rangle/\langle f_{S_c}\rangle$, where $f_{S_c,\mathrm{nl}}$ retains only the nonlinear source in the numerator of \autoref{eq:f_Sc}. Brackets denote averages over 50 snapshots. Faint points show individual snapshots. Colors denote the mean-field Alfv\'en Mach number $\M_A$ (labeled $\mathcal M_{A0}$). Filled circles (solid lines) show the isothermal runs at $\M_A=1,5,10$ and open squares (dashed line) the globally cooled $\gamma=5/3$ runs at $\M_A=10$. The gray band marks the two subsonic targets with no resolved range of source--cascade balance.}
    \vspace{-1em}
    \label{fig:source_fraction}
\end{figure}

    Taking the logarithmic derivative of \autoref{eq:density_spectrum_cascade} and applying \autoref{eq:inertial_flux_source} gives
    \begin{equation}
        \begin{aligned}
        \alpha_\rho &\simeq \alpha_{\rm nl}-1+\alpha_{\rm comp}-\alpha_{1+r}\\
        &\simeq \underbrace{\vphantom{\frac{k}{\Pi_{\rm cascade}}}\alpha_{\rm nl}}_{\text{transfer time}}-1
        +\underbrace{\frac{k\mathcal S_c(k)}{\Pi_{\rm cascade}(k)}}_{\text{source}}
        -\underbrace{\vphantom{\frac{k}{\Pi_{\rm cascade}}}\alpha_{1+r}}_{\text{flux ratio}},
        \end{aligned}
        \label{eq:density_slope_prediction}
    \end{equation}
    where $\alpha_\rho=d\ln P_{\rho/\rho_0-1}/d\ln k$, $\alpha_{\rm nl}=d\ln\tau_{\rm nl}/d\ln k$, $\alpha_{\rm comp}=d\ln|\Pi_{\rm cascade}|/d\ln k$, and $\alpha_{1+r}=d\ln|1+r|/d\ln k$. The ratio $k\mathcal S_c/\Pi_{\rm cascade}$ measures the fractional growth of the forward flux per unit $\ln k$. The flux ratio contributes to $\alpha_\rho$ only if $r$ varies with scale. For negligible $\mathcal S_c$ and constant $r$, the Kolmogorov scaling $\tau_{\rm nl}\propto k^{-2/3}$ recovers the passive-mixing index $\alpha_\rho=-5/3$ \citep{Lithwick2001_compressibleMHD}. Our fits to the hydrodynamic spectra of \citet{Alam2026_density} approach this value near $\M=1$ (\autoref{fig:alpha_rho}). In our MHD simulations, compression of the mean density (\autoref{eq:band_limited_source}) supplies variance even at $\M=0.5$ (\autoref{fig:source_fraction}).

    We test \autoref{eq:density_slope_prediction} using the measured sources, cascade fluxes and velocity spectra of the 33 isothermal simulations with target $\M\geq1$ and $\M_A=1,5,10$. We fit the density spectra at the 12 logarithmically spaced transfer-shell edges satisfying $4\leq kL<30$, above the driving band and below the approximate onset of numerical dissipation (\autoref{fig:source_div_flux_vs_k} and \autoref{fig:source_flux_balance_all}). We exclude $\M=0.5$ and $0.75$ because we find no comparable range of source--cascade balance (\hyperref[sec:density_model_applicability]{End Matter}).

    At $\M=10$, the source raises the mean predicted index from $-1.54$ to $-0.54$ (\autoref{fig:density_slope_balance}, top). Including the scale dependence of $r$ gives $-0.30$, compared with the measured $-0.41$. The predicted mean indices are systematically shallower by $0.10$--$0.13$ over $2\leq\M\leq10$.

\begin{figure*}
    \centering
    \includegraphics[width=\textwidth]{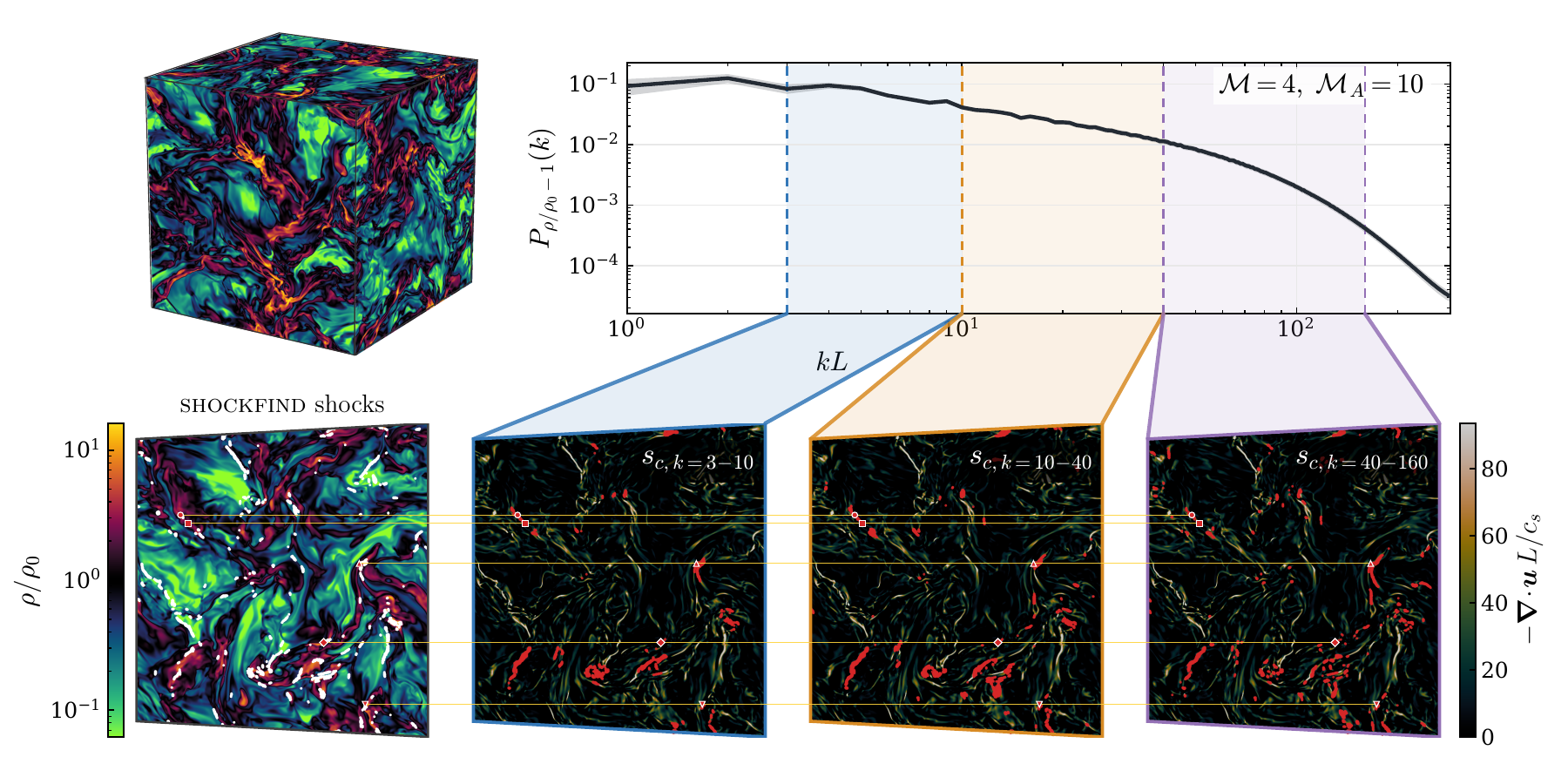}
    \vspace{-3em}
    \caption{\textbf{The same shocks supply density variance across broad wavenumber bands.} \textit{Top.} Density at $t=10t_0$ and mean density spectrum over the final 40 snapshots of the isothermal $(\M,\M_A)=(4,10)$ run. Shading marks $3<kL<10$, $10<kL<40$, and $40<kL<160$. \textit{Bottom left.} White marks the strongest $1\%$ of shocks identified by \textsc{shockfind} \citep{Lehmann2016} on a density slice. \textit{Bottom right.} Compression $-\bnab\cdot\bfu\,L/c_s$ in the same slice. Red highlights the $5\%$ of cells with the largest $s_{c,K}$ in each band (\autoref{eq:band_limited_source}). Yellow lines connect individual shocks across the panels.}
    \label{fig:shockfind_compressive_source_slice}
    \vspace{-1.5em}
\end{figure*}

    From $\M=2$ to $10$, we measure $\Delta\alpha_\rho\simeq0.61$, compared with $0.59$ predicted by \autoref{eq:density_slope_prediction}. The transfer-time exponent $\alpha_{\rm nl}$ changes by only $0.009$. The source accounts for $\simeq72\%$ of the predicted flattening and the scale dependence of $r$ for a further $\simeq27\%$. Thus, the density spectrum flattens primarily because compression drives a steeper increase in the cascade flux with $k$.

\textit{Linear and nonlinear sources---}
    The cascade transfers density variance across $k_c$, while compression can generate it directly in modes $k>k_c$ (\autoref{eqn:steady_state_eqn_kc}). To compare the two contributions, we measure
    \begin{equation}
        f_{S_c}(k_c)\equiv
        \frac{S_{c,>k_c}}
        {|\Pi_{a_s}(k_c)|+|\Pi_{A_c}(k_c)|+|S_{c,>k_c}|}.
        \label{eq:f_Sc}
    \end{equation}
    For $f_{S_c}>1/2$, the net source exceeds the sum of the magnitudes of the two cascade fluxes. At $k_cL=16$, $\langle f_{S_c}\rangle$ increases with $\M$ for $\M\geq1.5$ at every $\M_A$, reaching $0.81$--$0.85$ at $\M=10$ (\autoref{fig:source_fraction}). Yet the source can be just as important in subsonic turbulence. In the isothermal $\M_A=10$ runs, we measure $\langle f_{S_c}\rangle=0.85$ at $\M=0.5$ and $0.83$ at $\M=10$.

    The two branches in \autoref{fig:alpha_rho} differ in which source term dominates. At $\M=0.5$, compression of the mean density gives a positive linear source, while the nonlinear term is a weak sink (\autoref{eq:band_limited_source}). At $\M\simeq2$--$3$, compression of density fluctuations overtakes compression of the mean density for both equations of state (\autoref{fig:source_fraction}, inset). By $\M=10$, the nonlinear term accounts for $87$--$90\%$ of the source and alone exceeds both cascade fluxes combined.

    \textit{Shocks as broadband sources---}The spatial distribution of $s_{c,K}$ in \autoref{eq:band_limited_source} identifies where compression supplies variance to shell $K$.
    For the full-density source $-\rho^2\bnab\cdot\bfu^c/2$, compression supplies power and expansion removes it. The $\rho^2$ weighting favors strong shocks in dense plasma. In a given shell, the sign also depends on $\delta\rho_K$. At $(\M,\M_A)=(4,10)$, the same shocks coincide with large positive $s_{c,K}$ in all three bands spanning $3<kL<160$ (\autoref{fig:shockfind_compressive_source_slice}).

    At a fixed volume fraction of $2.5\%$, the cells selected by \textsc{shockfind} \citep{Lehmann2016} contribute an increasing fraction of the positive unfiltered source (\autoref{fig:source_fraction_full}). As $\M$ increases from $2$ to $10$, their contribution rises from $41\%$ to $86\%$ at $\M_A=1$ and from $56\%$ to $81\%$ at $\M_A=10$. Thin shocks have broad Fourier support. A single shock can therefore supply density variance directly to widely separated scales.

\vspace{-2em}
\section*{Discussion}\label{sec:discussion}
\vspace{-1em}
    In this Letter, we show that in compressible magnetized turbulence the density spectrum follows a power law without tracing the turbulent cascade. We drive only large-scale solenoidal motions, yet the mean source of density variance is positive in every fitted shell across all 65 simulations ($\M\simeq0.5$--$10$). In statistically steady ranges with negligible dissipation, the density-variance flux grows toward smaller scales, $d\Pi_{\rm cascade}/dk\simeq\mathcal S_c(k)>0$ (\autoref{eq:inertial_flux_source} and \autoref{fig:source_div_flux_vs_k}). We resolve no source-free inertial range for density variance. Strong shocks in dense plasma supply variance across $k$ space (\autoref{fig:shockfind_compressive_source_slice}). At $\M=10$, shocks in just $2.5\%$ of the volume account for over $80\%$ of the density variance generated by compression (\autoref{fig:source_fraction_full}). Hence, density spectra alone cannot uniquely identify the scales at which turbulence is driven \citep{Bialy2020,Colman2022_large_scale_driving} or dissipated \citep{2026A&A...707A.374V}, or establish a transition between two- and three-dimensional motions \citep{Elmegreen2001_LMC_structure,Block2010_LMC_spectrum}.

    We separate $\alpha_\rho$ into contributions from the cascade rate, the source flux, and the scale dependence of the flux ratio $r$ (\autoref{eq:density_slope_prediction}). The contribution from the cascade rate remains approximately constant for both equations of state (\autoref{fig:density_slope_balance} and \autoref{fig:cooled_comparison}). The source flux contains terms linear and quadratic in $\delta\rho$ (\autoref{eq:band_limited_source}). In subsonic flows, the linear term from compression of $\rho_0$ dominates the source (\autoref{fig:source_fraction}, inset), and the spectrum is already shallower than expected from the cascade alone. For both equations of state, the nonlinear term from compression of $\delta\rho$ takes over at $\M\simeq2$--$3$ and drives most of the predicted flattening at high $\M$.
            
    In Earth's magnetosheath, our MMS-1 fits show little correlation between $\alpha_\rho$ and $\log_{10}\M$ (Pearson coefficient $0.05$) over the subsonic range sampled \citep{Bandyopadhyay2025_MMS,Bandyopadhyay2025_MMS_data}. The flattening at higher $\M$ (\autoref{fig:alpha_rho}) is broadly consistent with the indices we infer from JWST and Herschel emission maps \citep{2026A&A...707A.374V,Miville2010}. In the near-Sun solar wind, PSP also measures a shallower spectrum as the turbulence approaches $\M=1$ \citep{Zhao2025_PSP_density}. To establish whether compression drives this flattening in the solar wind, we must distinguish variance generated at small scales from variance transferred there by the cascade (\autoref{eqn:steady_state_eqn_kc}). The planned HelioSwarm mission \citep{Klein2023_HelioSwarm} will measure proton density and velocity simultaneously at nine locations. With these measurements, we could extend multipoint analyses of the energy cascade \citep{Andres2019_MMS_compressible_cascade,Pecora2023_MMS_energy_transfer} to test whether the source of density variance grows relative to cascade transfer as the spectrum flattens.

\vspace{-2em}
\section*{Acknowledgments}
\vspace{-1.5em}
    We thank the SFIR group for their useful discussions of the work presented in this study, as well as James Stone, Pau Solé, Pedro Tarancón Álvarez, Pablo Tejerina Pérez and Leonid Sarieddine from The Geometry of Flows Simons Foundation Collaboration.
    I.~K. and S.~P.~O. acknowledge support from NSF grant AST240752. J.~R.~B. is supported by NASA through NASA Hubble Fellowship grant HST-HF2-51597.001-A, awarded by the Space Telescope Science Institute and administered by AURA for NASA under contract NAS5-26555. J.~R.~B. acknowledges high-performance computing resources provided by the Leibniz Rechenzentrum and the Gauss Centre for Supercomputing through grants pr73fi, pn76gi and pn76ga, and GCS large-scale project 10391, and allocation rrg-essick from the Digital Research Alliance of Canada. \\

    \noindent\textbf{AI Use Disclosure.} We used OpenAI Codex (GPT-6) to help draft and edit the manuscript, analyze the MMS-1 measurements, and prepare Figure~1. We used Codex (Astra 6.0, 6.2 and 6.3) to help prepare the data visualizations. The authors take full responsibility for the content of the manuscript.

\bibliography{main}
\clearpage
\section*{End Matter}
\label{sec:end_matter}
    \phantomsection\label{sec:numerical_setup}\textit{Numerical setup and driving---}We solve the forced ideal MHD equations,
    \begin{align}
        &\partial_t\rho+\bnab\cdot(\rho\bfu)=0,\label{eq:continuity_mhd}\\
        &\partial_t(\rho\bfu)+\bnab\cdot\left(\rho\bfu\otimes\bfu+p\mathbb I
        -\frac{\bfb\otimes\bfb}{\mu_0}\right)=\rho\bm f,\label{eq:momentum}\\
        &\partial_t E+\bnab\cdot\left[(E+p)\bfu
        -\frac{(\bfu\cdot\bfb)\bfb}{\mu_0}\right]
        =\rho\bfu\cdot\bm f-\mathcal L,\label{eq:mhd_energy}\\
        &\partial_t\bfb=\bnab\times(\bfu\times\bfb),\qquad\bnab\cdot\bfb=0,\label{eq:induction}
    \end{align}
    with total pressure $p=p_{\rm th}+B^2/(2\mu_0)$, energy density $E=\rho(e+u^2/2)+B^2/(2\mu_0)$ and specific internal energy $e$. Isothermal runs replace \autoref{eq:mhd_energy} with $p_{\rm th}=\rho c_s^2$. Otherwise, $p_{\rm th}=(\gamma-1)\rho e$, $\gamma=5/3$, and the volumetric cooling rate $\mathcal L$ offsets turbulent heating at each split source step,
    \begin{equation}
        \int_{\rm step}\mathcal L\,\mathrm dt=\rho(e^--e^+),\qquad
        e^+=e^-\frac{\rho_0 e_0}{\langle\rho e^-\rangle}.
        \label{eq:global_cooling}
    \end{equation}
    Here $e^-$ and $e^+$ denote $e$ before and after cooling, and brackets denote a volume average. Uniformly rescaling $e$ fixes its mass-weighted mean at $e_0=c_s^2/[\gamma(\gamma-1)]$ and shifts the specific entropy by a constant, preserving entropy fluctuations. We define $\M$ using $c_s=(\gamma\langle p_{\rm th}\rangle/\rho_0)^{1/2}$.

    We initialize uniform plasma at rest with $\bfb=B_0\hat{\bm z}$, $B_0=\sqrt{\mu_0\rho_0}\,\M_{\rm target}c_s/\mathcal M_{A,\rm target}$ and $\rho_0=c_s=L=1$. We use hybrid-precision \textsc{flash} \citep{Federrath2021} with the second-order MUSCL--Hancock scheme and HLL5R solver \citep{Bouchut2010,Waagan2011}. We omit explicit viscosity and resistivity. Numerical dissipation implies $\mathrm{Re}\sim(2\text{--}3)\times10^3$ and $\mathrm{Rm}\sim10^3$--$10^4$ \citep{Shivakumar2023_numerical_dissipation}.

    We generate a solenoidal Ornstein--Uhlenbeck acceleration ($\bnab\cdot\bm f=0$) with \textsc{TurbGen} \citep{Eswaran1988_forcing_numerical_scheme,Schmidt2009,Federrath2010_solendoidal_versus_compressive,Federrath2022_turbulence_driving_module}. Its parabolic spectrum peaks at $kL=2$ over $1.5\leq kL\leq2.5$, with correlation time $t_0=L/(2\M_{\rm target}c_s)$. We target $\M=0.5,0.75,1,1.5,2,3,\ldots,10$ at $\M_A=1,5,10$ (isothermal) and $\M_A=1,10$ (cooled). We tune the forcing amplitude in each run to keep the mean $\M$ over $3\leq t/t_0\leq10$ within $5\%$ of its target. We analyze the final 50 snapshots of each $10t_0$ run, spaced by $0.1t_0$.

    For each snapshot, we interpolate the logarithm of the shell-integrated power of $\rho/\rho_0-1$ linearly in $\ln k$ to the upper shell edges $kL=4\times2^{j/4}$. We use $j=0,\ldots,11$ for $\mathcal M_{\rm target}\geq1$ and $j=1,\ldots,5$ for $\mathcal M_{\rm target}=0.5,0.75$. We average the interpolated powers arithmetically over snapshots and fit $\ln P_{\rho/\rho_0-1}$ against $\ln k$ by unweighted least squares. In \autoref{fig:alpha_rho}, vertical bars give the sample standard deviation of the 50 individual slopes. We time-average the bulk-subtracted rms Mach number over the same interval.

\phantomsection\label{sec:transfer_derivation}
\textit{Derivation of density transfer functions---}Substituting $\rho=\rho_0+\delta\rho$ and $\bfu=\bfu^s+\bfu^c$ into \autoref{eq:continuity_mhd}, with $\bnab\cdot\bfu^s=0$ and $\bnab\times\bfu^c=0$, gives
\begin{equation}
    \partial_t\rho+(\bfu^s+\bfu^c)\cdot\bnab\delta\rho
    +\delta\rho\bnab\cdot\bfu^c=-\rho_0\bnab\cdot\bfu^c.
    \label{eq:continuity}
\end{equation}
The right-hand side describes compression of the mean density. We project $\rho$ onto nonoverlapping Fourier shells,
\begin{equation}
    \rho_K(\bm{x})=\mathcal P_K\rho\equiv\int d^3\bm{k}\,\chi_K(|\bm{k}|)\tilde{\rho}(\bm{k})e^{2\pi i\bm{k}\cdot\bm{x}},
    \label{eq:shell_filtered_density}
\end{equation}
where $\tilde\rho$ is the Fourier transform of $\rho$, $\bm x$ is position, $\bm k$ is the wavevector and $\chi_K$ is unity inside shell $K$ and zero elsewhere. For $K>0$, $\rho_K=\delta\rho_K$. Shell orthogonality and self-adjointness of $\mathcal P_K$ give
\begin{equation}
\begin{aligned}
\frac{dP_K}{dt}
&=\sum_{Q>0}\bigl[T_{\rho\rho}^{a_s}(Q,K)+T_{\rho\rho}^{a_c}(Q,K)\\
&\qquad+T_{\rho\rho}^{c}(Q,K)\bigr]+S^c_{\rho\rho, \rm l}(K),
\end{aligned}
\label{eq:shell_power_budget_raw}
\end{equation}
where $Q$ and $K$ denote donor and receiver density shells. The raw contributions from solenoidal advection, compressible advection, compression of \textit{pre-existing} density fluctuations, and creation of \textit{new} density fluctuations from the mean density (the linear $Q=0$ term) are
\begin{align}
T_{\rho\rho}^{a_s}(Q,K)
&=-\int dV\,\delta\rho_K\bfu^s\cdot\bnab\delta\rho_Q,
\label{eq:T_as}\\
T_{\rho\rho}^{a_c}(Q,K)
&=-\int dV\,\delta\rho_K\bfu^c\cdot\bnab\delta\rho_Q,
\label{eq:T_ac}\\
T_{\rho\rho}^{c}(Q,K)
&=-\int dV\,\delta\rho_K\delta\rho_Q\bnab\cdot\bfu^c,
\label{eq:T_c}\\
S^c_{\rho\rho, \rm l}(K)
&=-\rho_0\int dV\,\delta\rho_K\bnab\cdot\bfu^c.
\label{eq:L_K}
\end{align}
The first three denote density power transfer between modes of the mass density power spectrum; they do not describe exchange between distinct energy reservoirs, as in kinetic-to-magnetic transfers for dynamos \citep{Alexakis2005_shell_to_shell,Mininni2005_transfer_functions}. 

\begin{figure}
    \centering
    \includegraphics[width=\linewidth]{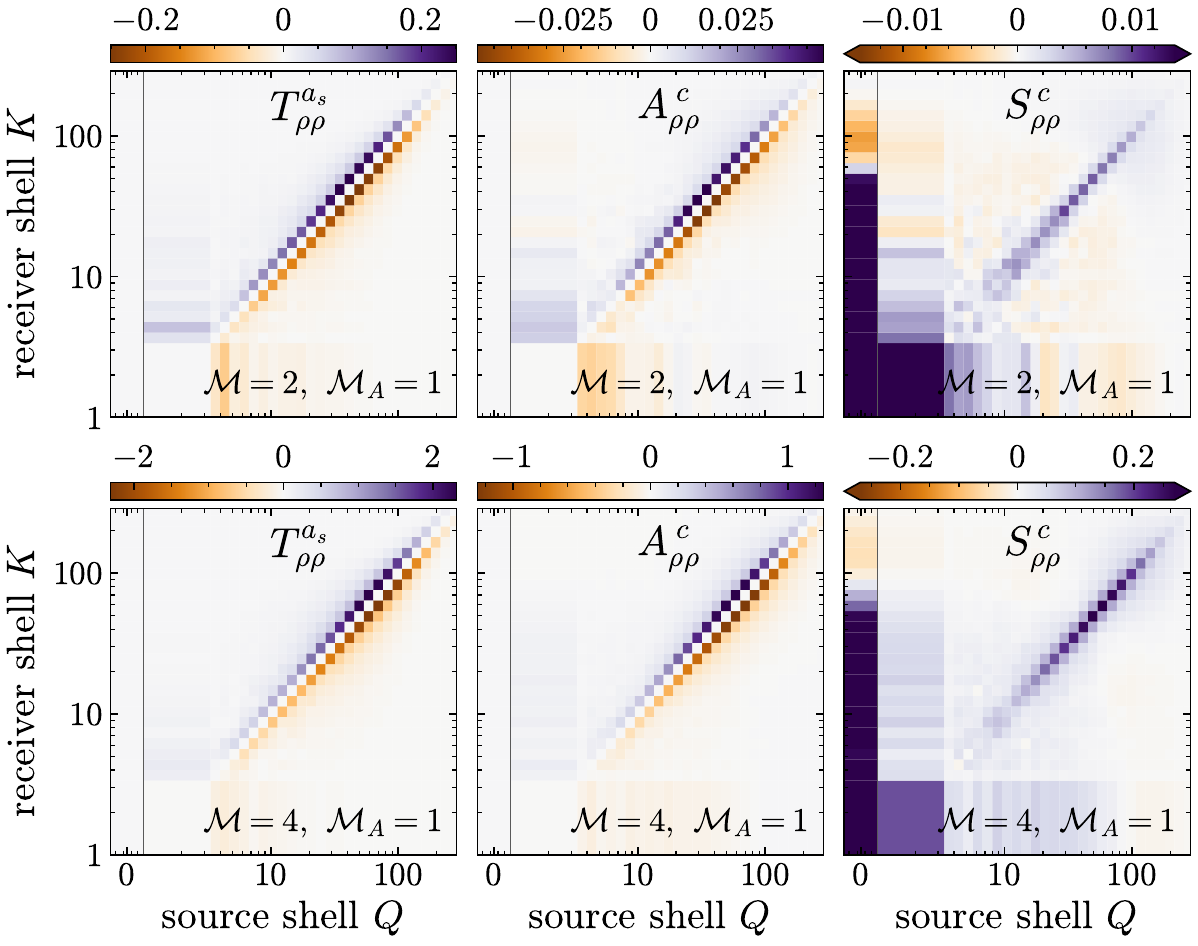}
    \caption{Shell-to-shell transfer functions for the isothermal runs at $(\M,\M_A)=(2,1)$ (top) and $(4,1)$ (bottom). Columns show solenoidal transfer $T_{\rho\rho}^{a_s}$, conservative compressible transfer $A_{\rho\rho}^{c}$, and compressive source $S_{\rho\rho}^{c}$ (including the $Q=0$ $S^c_{\rho\rho, \rm l}$ contribution), with donor shell $Q$ horizontally and receiver shell $K$ vertically. Conservative transfers are antisymmetric about $Q=K$, whereas the nonlinear ($Q>0$) source is symmetric.}
    \label{fig:transfer_functions}
\end{figure}

A cascade shell-to-shell transfer is antisymmetric, $T(Q,K)=-T(K,Q)$: what one shell loses, another gains. For periodic boundaries,
$\int dV\,\bnab\cdot(\delta\rho_K\delta\rho_Q\bfu)=0$, which yields
\begin{align}
\int dV\,\delta\rho_K\bfu\cdot\bnab\delta\rho_Q
&=-\int dV\,\delta\rho_Q\bfu\cdot\bnab\delta\rho_K\nonumber\\
&\quad-\int dV\,\delta\rho_K\delta\rho_Q\bnab\cdot\bfu.\label{eq:advection_integration_by_parts}
\end{align}
For $\bnab\cdot\bfu^s=0$, this identity gives
\begin{equation}
T_{\rho\rho}^{a_s}(Q,K)=-T_{\rho\rho}^{a_s}(K,Q),\label{eq:solenoidal_transfer_antisymmetry}
\end{equation}
redistributing density variance without changing its total. Compressible advection instead satisfies
\begin{equation}
T_{\rho\rho}^{a_c}(Q,K)+T_{\rho\rho}^{a_c}(K,Q)
=-T_{\rho\rho}^{c}(Q,K),\label{eq:compressible_transfer_symmetry}
\end{equation}
where $T_{\rho\rho}^{c}$ is symmetric. The combined compressible contribution therefore separates into antisymmetric exchange and non-linear symmetric production:
\begin{align}
A_{\rho\rho}^{c}(Q,K)
&=\frac{T_{\rho\rho}^{a_c}(Q,K)-T_{\rho\rho}^{a_c}(K,Q)}{2}
\nonumber\\
&=T_{\rho\rho}^{a_c}(Q,K)+\frac{1}{2}T_{\rho\rho}^{c}(Q,K),\label{eq:antisymmetric_compressive_transfer}\\
S_{\rho\rho, \rm nl}^{c}(Q,K)
&=\frac{1}{2}T_{\rho\rho}^{c}(Q,K).\label{eq:nonlinear_compressive_source}
\end{align}
The total source combines the linear and nonlinear terms
\begin{align}
    S^c_{\rho\rho}(K) = S^c_{\rho\rho, \rm l}(K)+\sum_{Q>0}S^c_{\rho\rho, \rm nl}(Q,K),\label{eq:total_compressive_source}
\end{align}
where $\sum_{Q>0}\delta\rho_Q=\delta\rho$ gives the integrand in \autoref{eq:band_limited_source}. \autoref{fig:transfer_functions} shows the antisymmetric cascade transfers and symmetric nonlinear source. Including numerical dissipation $\mathcal D_K$ in \autoref{eq:shell_power_budget_raw} gives \autoref{eq:shell_power_evolution}. Summing over $K>k$ cancels exchanges with both $Q,K>k$. The cascade flux and cumulative source in \autoref{eqn:steady_state_eqn_kc} are
\begin{align}
    \Pi_{\rm cascade}(k)
    &\equiv\Pi_{a_s}(k)+\Pi_{A_c}(k)\nonumber\\
    &=\sum_{K>k}\sum_{0<Q\leq k}\left[T_{\rho\rho}^{a_s}(Q,K)+A_{\rho\rho}^{c}(Q,K)\right],\label{eq:cascade_flux_definition}\\
    S_{c,>k}&\equiv\sum_{K>k}S_{\rho\rho}^{c}(K).\label{eq:cumulative_source_definition}
\end{align}

\phantomsection\label{sec:density_model_applicability}
\textit{Applicability of the spectral-index model---} \autoref{eqn:steady_state_eqn_kc} holds throughout our $(\mathcal M,\mathcal M_A)$ ensemble.
At target $\mathcal M=0.5$ and $0.75$, we do not find a comparable range of source--cascade balance. The five-point fits characterize these spectra over a narrower interval and serve only as a comparison.

Our simulations cover $\M_A\geq1$. For $\M_A<1$, $v_{A,0}>u_0$ and the mean field
produces anisotropic density and velocity statistics \citep{Beattie2020,Beattie2022energy_balance}. Driven incompressible MHD can accumulate energy in modes with $k_\parallel=0$,
\citep{Bigot2011_2D_states_in_MHD}, while compressible turbulence retains parallel compressions and shocks
\citep{Beattie2020c}. The shell-integrated velocity spectrum combines these motions without resolving their directional dynamics, so the isotropic estimate in \autoref{eq:density_nonlinear_time} may not measure the density-transfer time. Extending the spectral-index model into the sub-Alfv\'enic regime requires testing an anisotropic transfer time against the measured density-variance flux.

\begin{figure}
    \centering
    \includegraphics[width=\linewidth,trim=0 10bp 0 6bp]{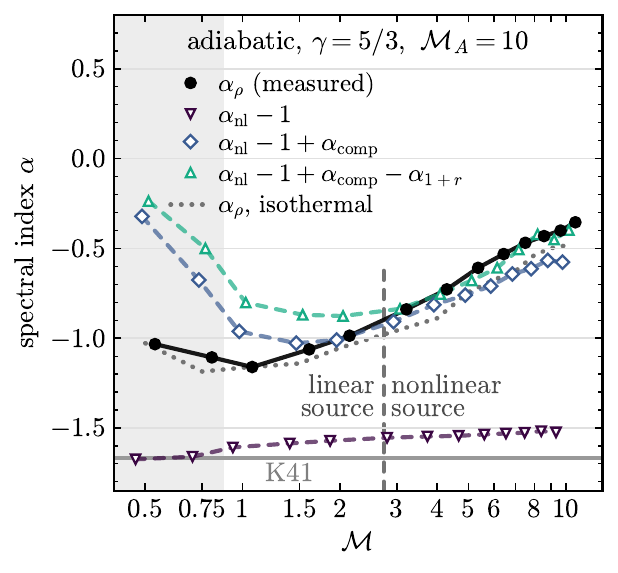}
    \caption{\textbf{The source dominates the Mach dependence of $\alpha_\rho$ for both equations of state.} Black circles and the gray dotted curve show the measured $\alpha_\rho$ at $\M_A=10$ for the globally cooled $\gamma=5/3$ runs (labeled adiabatic) and the isothermal runs, respectively. Open symbols show successive estimates of $\alpha_\rho$ for the cooled runs (\autoref{eq:density_slope_prediction}), as in \autoref{fig:density_slope_balance}. The vertical dashed line marks the approximate transition to nonlinear source domination. We show the subsonic runs (gray band) for comparison only.}
    \label{fig:cooled_comparison}
\end{figure}

\phantomsection\label{sec:adiabatic_sims}
\textit{Equation of state---}At $\M_A=10$, the nonlinear source overtakes the linear source at $\M\simeq2$--$3$ in both ensembles. By $\M=10$, both reach $\langle f_{S_c}\rangle\simeq0.83$ at $k_cL=16$ (\autoref{fig:source_fraction}). Over $3\leq\M\leq10$, the globally cooled spectra are shallower by $0.10$--$0.16$ (\autoref{fig:cooled_comparison}). Yet we measure nearly identical flattening, $\Delta\alpha_\rho=0.47$ (isothermal) and $0.49$ (cooled). For the cooled runs, \autoref{eq:density_slope_prediction} predicts $\Delta\alpha_\rho=0.44$, with $0.30$ from the source. As in the isothermal case, compression drives the spectral flattening even with independent entropy fluctuations (\autoref{eq:global_cooling}).

\clearpage 
\onecolumngrid

\setcounter{page}{1}
\renewcommand{\thepage}{S\arabic{page}}
\setcounter{secnumdepth}{1}
\setcounter{section}{0}
\setcounter{subsection}{0}
\renewcommand{\thesection}{\Roman{section}}
\renewcommand{\theHsection}{supp.\arabic{section}}
\renewcommand{\theHsubsection}{supp.\arabic{section}.\arabic{subsection}}
\setcounter{equation}{0}
\setcounter{figure}{0}
\setcounter{table}{0}
\renewcommand{\theequation}{S\arabic{equation}}
\renewcommand{\thefigure}{S\arabic{figure}}
\renewcommand{\thetable}{S\arabic{table}}

\renewcommand{\theHequation}{supp.\arabic{equation}}
\renewcommand{\theHfigure}{supp.\arabic{figure}}
\renewcommand{\theHtable}{supp.\arabic{table}}

\begin{center}
    {\large\bfseries Supplemental Material\par}
    \medskip
    {\large The density spectrum does not trace the cascade
    in magnetized turbulence\par}
    \smallskip
    Ish Kaul, James R. Beattie, and S. Peng Oh
\end{center}

\section{Source--cascade balance and the spectral fitting interval}
\begin{figure}[htbp]
    \centering
    \includegraphics[width=\linewidth]{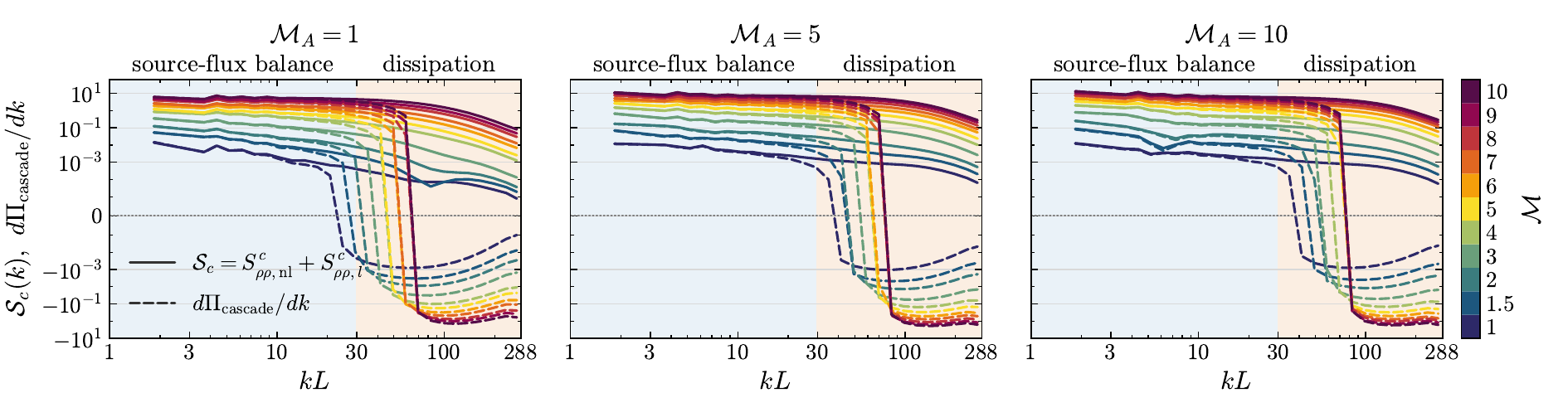}
    \caption{\textbf{The source--cascade balance extends to smaller scales at higher $\M$.} Solid and dashed curves show $\mathcal S_c(k)$ and $d\Pi_{\rm cascade}/dk$, respectively, for all 33 isothermal simulations with target $\M\geq1$. Panels show $\M_A=1,5,10$ from left to right, with colors denoting $\M$. Blue and orange shading indicate the approximate ranges of source--cascade balance and numerical dissipation, respectively.}
    \label{fig:source_flux_balance_all}
\end{figure}

In statistical steady state, compression increases the density-variance flux toward smaller scales, $d\Pi_{\rm cascade}/dk\simeq\mathcal S_c(k)>0$, wherever dissipation is negligible (\autoref{eq:inertial_flux_source}). \autoref{fig:source_flux_balance_all} extends the comparison in \autoref{fig:source_div_flux_vs_k} to all 33 isothermal simulations with target $\M\geq1$, 11 at each $\M_A=1,5,10$. At each $\M_A$, this balance extends to larger $k$ as $\M$ increases. As numerical dissipation becomes important, $d\Pi_{\rm cascade}/dk$ falls below $\mathcal S_c(k)$ and eventually changes sign, while the source remains positive. Since the onset of dissipation varies across simulations, we adopt $kL\simeq30$ as a common upper fitting boundary. We measure $\alpha_\rho$ at the 12 logarithmically spaced transfer-shell edges satisfying $4\leq kL<30$, above the driving band.
\section{Reconstructing the density spectrum}
\begin{figure}[htbp]
    \centering
    \includegraphics[width=\linewidth]{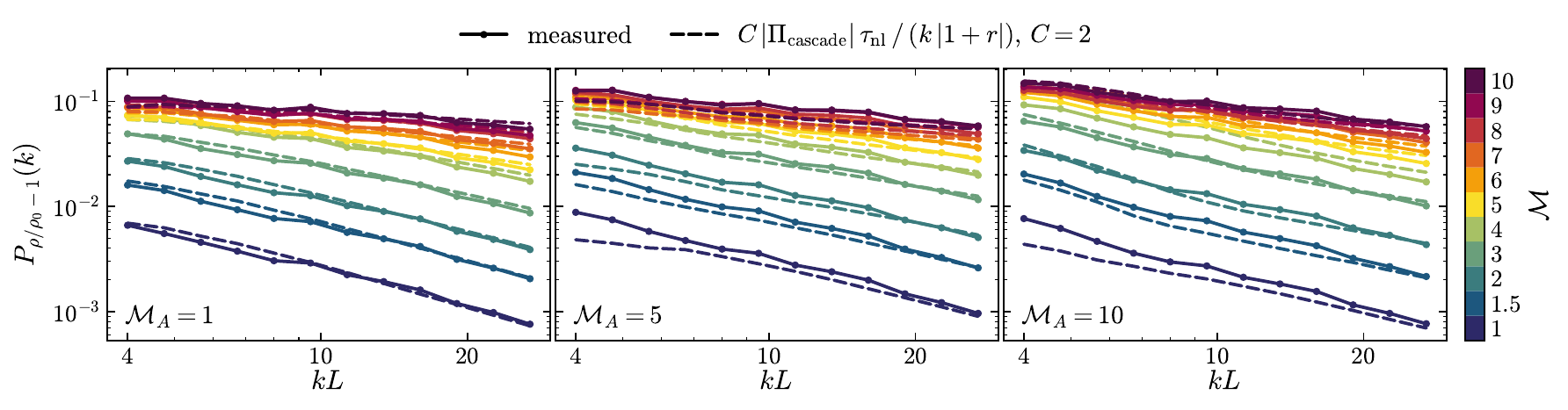}
    \caption{\textbf{The reconstructed spectra capture both the increase in density power and the spectral flattening with increasing $\M$.} Solid and dashed curves show the measured and reconstructed $P_{\rho/\rho_0-1}(k)$, respectively. We use \autoref{eq:density_spectrum_cascade} with a single normalization $C=2$ across all 33 isothermal simulations with target $\M\geq1$. Panels show $\M_A=1,5,10$ from left to right, with colors denoting $\M$.}
    \label{fig:density_spectrum_reconstruction}
\end{figure}

Since the normalization $C$ drops out of the spectral index (\autoref{eq:density_slope_prediction}), the amplitude of the density spectrum provides an additional test of \autoref{eq:density_spectrum_cascade}. We reconstruct $P_{\rho/\rho_0-1}(k)$ from the measured cascade fluxes and velocity spectra of the 33 isothermal simulations in \autoref{fig:source_flux_balance_all}. With a single normalization $C=2$, we recover both the increase in density power and the flattening of the spectrum with increasing $\M$ at all three $\M_A$ (\autoref{fig:density_spectrum_reconstruction}). The largest relative discrepancies occur near the driving scales at $\M=1$ and $\M_A=5,10$, where \autoref{eq:density_spectrum_cascade} underestimates the measured power.

\section{Spatial concentration of the density-variance source}
\label{sec:s_c_cdf_vs_M}
\begin{figure}
    \centering
    \includegraphics[width=\linewidth]{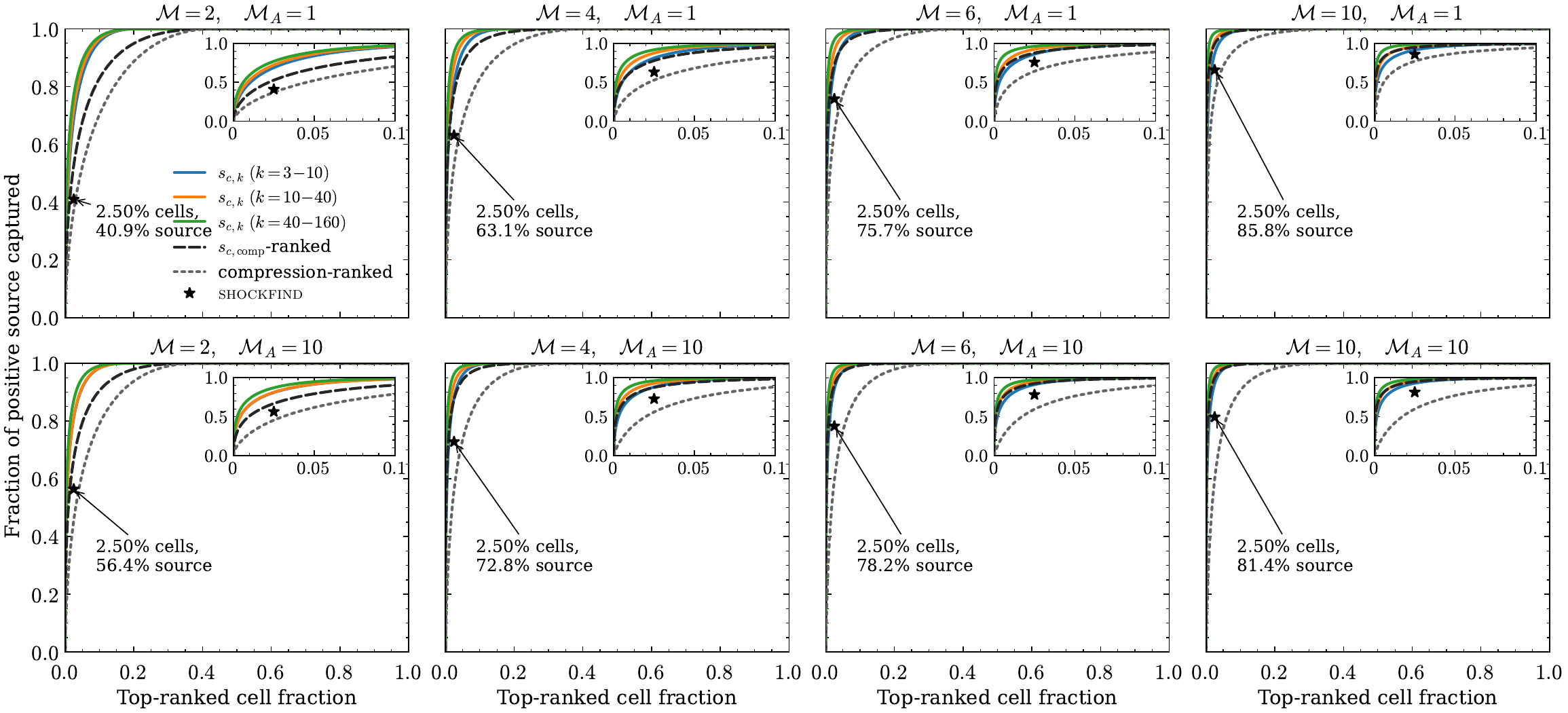}
    \caption{\textbf{The density-variance source becomes increasingly concentrated in shocks at higher $\M$.} Cumulative fraction of the positive source as a function of the fraction of highest-ranked cells for eight isothermal simulations with $\M=2,4,6,10$ (columns) and $\M_A=1,10$ (rows). Solid curves show the three wavenumber bands in \autoref{fig:shockfind_compressive_source_slice}, with cells ranked independently by $s_{c,K}$. For the unfiltered source $s_{c,\rm comp}$, black dashed and gray dotted curves rank cells by $s_{c,\rm comp}$ and $-\bnab\cdot\bfu$, respectively. Stars show the fraction captured by \textsc{shockfind} at a fixed volume fraction of $2.5\%$, exceeding $80\%$ at $\M=10$. Insets show the highest-ranked $10\%$ of cells.}
    \label{fig:source_fraction_full}
\end{figure}

The source supplying density variance across $3<kL<160$ is highly localized in space (\autoref{fig:shockfind_compressive_source_slice}). To quantify this concentration, we rank cells independently in each wavenumber band by $s_{c,K}$ (\autoref{eq:band_limited_source}). The fraction of the positive source contained in a set of cells $A$ is $\sum_{i\in A}[s_i]_+/\sum_i[s_i]_+$, where $s_i$ is the local source in cell $i$, $[s]_+=\max(s,0)$, and the denominator sums over the entire volume. Across all eight simulations, the highest-ranked $5\%$ of cells account for over $80\%$ of the positive source in each band (\autoref{fig:source_fraction_full}). At $(\M,\M_A)=(4,10)$, these fractions reach approximately $96\%$, $98\%$, and $99\%$, in order of increasing $k$.

The $\rho^2$ weighting of the full-density source, $-\rho^2\bnab\cdot\bfu^c/2$, implies that the strongest compression need not coincide with the strongest source of density variance. We therefore compare cells identified by \textsc{shockfind} \citep{Lehmann2016} with those having the largest $-\bnab\cdot\bfu$, fixing the volume fraction of each selection to $2.5\%$. At $(\M,\M_A)=(4,10)$, these selections account for $72.8\%$ and $\simeq56\%$ of the positive unfiltered source, respectively (\autoref{fig:source_fraction_full}). Across all eight simulations, \textsc{shockfind} consistently captures a larger fraction of the source, highlighting the importance of strong shocks in dense plasma.

\section{Spectral conventions}
\label{sec:spectral_conventions}
We adopt the Fourier convention $e^{2\pi i\bm k\cdot\bm x}$ (\autoref{eq:shell_filtered_density}), such that a fluctuation of wavelength $\lambda$ has $kL=L/\lambda$. In our units, $L=1$, so $k$ and $kL$ are numerically identical. The shell-integrated density spectrum $P_{\rho/\rho_0-1}(k)$ measures density-contrast variance per unit $k$. Since $dk=k\,d\ln k$, the quantity $kP_{\rho/\rho_0-1}(k)$ in \autoref{eq:density_spectrum_cascade} measures variance per logarithmic interval in $k$. The velocity power $P_v(k_j)$ in \autoref{eq:density_nonlinear_time} is already integrated over shell $j$. We absorb $k$-independent normalization factors into $C$, leaving $\alpha_\rho$ unchanged. Since $1+r=\Pi_{\rm cascade}/\Pi_{a_s}$, the logarithmic derivatives in \autoref{eq:density_slope_prediction} require both fluxes to remain nonzero throughout the fitting interval.

\section{Published simulation spectra}
\label{sec:published_simulation_comparison}

To establish the generality of the $\alpha_\rho$--$\M$ relation, we compare our simulations with 59 density spectral indices from 13 published studies spanning $0.1\leq\M\leq52$ (\autoref{fig:alpha_rho}). These include isothermal hydrodynamic \citep{Kim2005,Kritsuk2007,Federrath2009,Konstandin2016,Squire2017,dumond2026,Alam2026_density} and magnetohydrodynamic \citep{Padoan2004_density_spectra,Kowal2007,Kritsuk2009_magnetized_turbulence} turbulence, early turbulent states in self-gravitating simulations \citep{Collins2012_density_states,Federrath2013b}, and turbulence driven by localized outflows \citep{Moraghan2015_outflows}. Colors distinguish studies and symbols distinguish solenoidal, compressive, mixed, and outflow driving. For studies reporting three-dimensional spectral densities $\Phi_\rho(k)\propto k^\beta$, we obtain the shell-integrated index $\alpha_\rho=\beta+2$. We retain the published uncertainties, including temporal variations where reported. The symbol $\times2$ denotes coincident measurements. For \citet{dumond2026}, we infer the nominal $\M$ by matching simulations of equal resolution in order of increasing density variance to their companion study \citep{Dumond2025_density_fluctuations}.

For the eight isothermal simulations of \citet{Alam2026_density} spanning $0.1\leq\M\leq10$, we infer $\alpha_\rho$ from their archived mean pressure spectra. Since $p=c_s^2\rho$, the pressure and density spectra have identical power-law indices. We fit $\ln P_p$ against $\ln k$ by unweighted least squares over $5\leq kL\leq12$. The vertical bars denote formal $1\sigma$ regression uncertainties, excluding temporal variability and sensitivity to the fitting interval. For our simulations, we use the fitting procedure described in the \hyperref[sec:numerical_setup]{End Matter}. For \citet{Konstandin2016}, we extract the four $1024^3$ measurements from their Figure~8. The dashed curve in \autoref{fig:alpha_rho} shows their empirical relation, $\alpha_\rho=-2.1\M^{-0.33}$, beginning at $\M\simeq0.5$ and extrapolated beyond their highest-resolution measurements at $\M\simeq12.7$.

\section{Observational density spectra and Mach numbers}
\label{sec:observational_comparison}

We compare our simulations with density spectra in Earth's magnetosheath, the near-Sun solar wind, and the interstellar medium (\autoref{fig:alpha_rho}). We fit MMS-1 density spectra and use the published PSP indices \citep{Zhao2025_PSP_density}. In both cases we retain the turbulent Mach numbers reported for the corresponding intervals \citep{Bandyopadhyay2025_MMS_data,Zhao2025_PSP_density}. For interstellar observations, we infer $\alpha_\rho$ from H\,\textsc{i}, polycyclic aromatic hydrocarbon (PAH), and dust emission spectra. Consistent with the large-scale characterization of our simulations, we estimate $\M$ from the largest available turbulent velocity scales, without extrapolating to the smaller scales probed by the density spectra. We detail the spectral conversions, thermodynamic assumptions, and sound-speed conventions for each observation below.

\subsection{Spectral conventions}
\label{sec:obs_spectral_conventions}

For a line of sight along $z$, the column density $\Sigma(x,y)=\int dz\,\rho(x,y,z)$ satisfies $\tilde{\Sigma}(k_x,k_y)=\tilde{\rho}(k_x,k_y,0)$. For statistically isotropic turbulence, the projected spectral density therefore inherits the exponent $\beta$ of the three-dimensional spectral density $\Phi_\rho(k)\propto k^\beta$. Integrating over spherical Fourier shells gives $P_\rho(k)=4\pi k^2\Phi_\rho(k)$, hence $\alpha_\rho=\beta+2$. We apply this conversion to emission tracing column density on scales small compared with the line-of-sight depth. Finite emitting depth, thermodynamic phase selection, and anisotropy introduce systematic uncertainties in the inferred $\alpha_\rho$.

Under Taylor's frozen-flow hypothesis, spacecraft measurements sample a one-dimensional cut through the density field, with frequency $f=Uq$, where $U$ is the mean plasma speed relative to the spacecraft and $q$ is the wavenumber along the flow. Integrating over transverse wavenumbers for statistically isotropic turbulence gives $P_{\rm 1D}(q)\propto\int_q^\infty P_\rho(k)\,\mathrm{d}k/k$. For a sufficiently broad power law with $\alpha_\rho<0$, $P_{\rm 1D}(q)\propto q^{\alpha_\rho}$, preserving the spectral index in frequency space. We therefore use our MMS-1 frequency indices and the PSP indices of \citet{Zhao2025_PSP_density} directly in \autoref{fig:alpha_rho}. Anisotropy and departures from Taylor's hypothesis introduce systematic uncertainties in this comparison.

\subsection{Earth's magnetosheath: MMS}\label{sec:mms_spectra}

\citet{Bandyopadhyay2025_MMS} estimate $\M$ from ion velocities and temperatures and average the estimates over the four MMS spacecraft. We adopt the 932 intervals and $\M$ values in their public catalogue \citep{Bandyopadhyay2025_MMS_data}. For each interval, we use MMS-1 Level~2 burst measurements of the ion moments from the Fast Plasma Investigation (FPI) at $0.15\,\mathrm{s}$ cadence \citep{Gershman2022_MMS1_DIS} and the magnetic field from the fluxgate magnetometer at $128\,\mathrm{Hz}$ \citep{Russell2022_MMS1_FGM}. We require contiguous ion samples covering at least $99\%$ of the interval and valid magnetic measurements covering at least $95\%$. We exclude two intervals with invalid ion moments and 307 with FPI error bits 0, 1, 7, 11, or 13 set in any sample.

We divide each ion number-density record into two segments, each spanning two thirds of the interval, with $50\%$ overlap. We subtract the mean of each segment before applying a Hann window to prevent leakage of the mean into nonzero frequencies. We average the two periodograms and adopt the frequency band of \citet{Li2020_MMS_density}, \mbox{$0.02\,\mathrm{Hz}\leq f\leq U/(2\pi r_{\rm g})$}, where $U$ is the mean ion speed and $r_{\rm g}=\sqrt{2m_p k_{\rm B}\langle T_{i,\perp}\rangle}/(e\langle|\bfb|\rangle)$ is the proton gyroradius. Here $m_p$ and $e$ are the proton mass and charge, $T_{i,\perp}$ is the perpendicular ion temperature, and brackets denote interval averages. We obtain $\alpha_\rho$ by a least-squares fit to the mean power spectrum in log--log space, weighting each Fourier bin equally. Requiring at least ten bins spanning a factor of three in frequency excludes 109 more intervals.

The 514 remaining intervals span $0.046\lesssim\M\lesssim0.56$, below the transition to nonlinear source dominance. The median index is $\alpha_\rho=-1.69$. The Pearson correlation between $\alpha_\rho$ and $\log_{10}\M$ is $0.05$, with a $95\%$ interval of $[-0.04,0.14]$ from $10^4$ bootstrap resamples of the 164 observing days. We estimate the joint probability density in $(\log_{10}\M,\alpha_\rho)$ with one equally weighted Gaussian kernel per interval. Each kernel has covariance $N^{-1/3}$ times the sample covariance, with $N=514$. The blue contours in \autoref{fig:alpha_rho} bound the highest-density regions containing $50\%$ and $80\%$ of the integrated probability. We used OpenAI Codex (GPT-6) to help write and test the code for the MMS-1 spectral fits and probability contours.

\subsection{Near-Sun solar wind: PSP}

\citet{Zhao2025_PSP_density} find that the density spectrum flattens with increasing $\M$ in the near-Sun solar wind. Using PSP Encounter 19 measurements, they average one-hour wavelet spectra of proton number-density fluctuations over five turbulent Mach-number bins. Their Figure~5(b) reports power-law fits over $0.01\leq f/\mathrm{Hz}\leq0.1$ for the two outermost bins, yielding $\alpha_\rho=-1.87$ for $\mathcal M\in[0.09,0.29]$ and $\alpha_\rho=-1.41$ for $\mathcal M\in[0.88,1.08]$. In \autoref{fig:alpha_rho}, we place the stars at the arithmetic bin centers, $\mathcal M=0.19$ and $0.98$, with horizontal bars spanning each bin. We omit vertical bars since \citet{Zhao2025_PSP_density} report no uncertainties on these indices.

We retain the turbulent sonic Mach numbers of \citet{Zhao2025_PSP_density}, $\mathcal M=\langle\delta v^2\rangle^{1/2}/c_s$, with $c_s^2=\gamma k_B(T_p+T_e)/m_p$, $\gamma=1.29$, and $T_e=T_p$ when electron temperatures are unavailable. For SPAN-I measurements, they assume axisymmetry about the radial direction, yielding $\langle\delta v^2\rangle=\langle\delta v_R^2\rangle+2\langle\delta v_N^2\rangle$, where $R$ and $N$ denote the radial and normal components. Adopting $\gamma=1$ at fixed temperatures and velocities would increase $\mathcal M$ by $\simeq14\%$. The reported spectra combine sub- and super-Alfv\'enic bulk flows. For radial solar wind speeds $V_R\leq V_A$, Taylor's hypothesis may break down \citep{Zhao2025_PSP_density}, limiting the correspondence between the measured frequency indices and $\alpha_\rho$.

\subsection{Local warm neutral medium: H I}

\citet{Marchal2021_wnm_turbulence} isolate the local warm neutral medium (WNM) using the ROHSA Gaussian decomposition of GHIGLS H\,\textsc{i} 21-cm observations toward the North Ecliptic Pole. Accounting for the telescope beam and instrumental noise, they measure a column-density spectral index $\beta=-3.04\pm0.08$ (their Figure~11). Applying the spectral conversion in \hyperref[sec:obs_spectral_conventions]{Sec.~\ref*{sec:observational_comparison}} yields an apparent shell-integrated index $\alpha_\rho=\beta+2=-1.04\pm0.08$ (\autoref{fig:alpha_rho}). Their numerical experiments demonstrate that partial volume filling by the WNM can flatten the projected spectrum, making the observations compatible with an intrinsic $\Phi_\rho(k)\propto k^{-11/3}$. The vertical error bar includes only the uncertainty in the measured spectral index.

The H\,\textsc{i} column-density map spans $63\,\mathrm{pc}$ on the sky, while the turbulent linewidth probes motions across the estimated depth of the local H\,\textsc{i} layer, $L_z=(130\pm20)\,\mathrm{pc}$. From the line-of-sight turbulent velocity dispersion $\sigma_{v_z}(L_z)$, \citet{Marchal2021_wnm_turbulence} infer $\mathcal M_{\rm ad}=\sqrt{3}\sigma_{v_z}(L_z)/c_{\rm ad}=0.87\pm0.15$. At fixed temperature and composition, $c_{\rm ad}=\sqrt{5/3}\,c_{\rm iso}$, yielding $\mathcal M=\sqrt{5/3}\,\mathcal M_{\rm ad}=1.12\pm0.19$. We adopt this large-scale estimate in \autoref{fig:alpha_rho}, without extrapolating to the smaller scales probed by the column-density spectrum.

\subsection{Pleiades: JWST PAH emission}

\citet{2026A&A...707A.374V} measure the two-dimensional power spectra of PAH emission in the Pleiades using JWST/NIRCam F335M observations. In two regions near Merope (Field~1, Cuts~1 and~2), they separate the anisotropic PAH emission from an isotropic cosmic infrared background residual. The spectral power peaks perpendicular to the PAH striations, with spectral indices $\beta_\perp=-3.44\pm0.05$ and $-3.54\pm0.04$, respectively (their Table~6). Despite the strong anisotropy in amplitude, the parallel and perpendicular spectral indices agree within uncertainties. Assuming PAH emission traces column density, we adopt $\beta_\perp$ as a proxy for $\beta$, yielding $\alpha_\rho=-1.44\pm0.05$ and $-1.54\pm0.04$ (\autoref{fig:alpha_rho}). The vertical bars span the 16th--84th posterior percentiles and exclude systematic uncertainties associated with the tracer and projection.

For both regions, we adopt the large-scale velocity dispersion $v_L=2\,\mathrm{km\,s^{-1}}$ at $L=3\,\mathrm{pc}$ estimated by \citet{2026A&A...707A.374V} from the relative velocities of interstellar tracers across the Pleiades nebula \citep{Ritchey2006_Pleiades}. Assuming a characteristic cold neutral medium temperature $T=80\,\mathrm K$, we obtain $c_s=[k_BT/(1.4m_H)]^{1/2}=0.69\,\mathrm{km\,s^{-1}}$. Identifying $v_L$ with the three-dimensional rms velocity gives $\mathcal M=v_L/c_s=2.9$. Alternatively, interpreting $v_L$ as a one-dimensional dispersion and assuming isotropy yields $\mathcal M=\sqrt{3}v_L/c_s=5.0$. The green span in \autoref{fig:alpha_rho} illustrates this systematic uncertainty. Both estimates characterize the nebula as a whole, without extrapolation to the $0.2$--$10\,\mathrm{mpc}$ scales probed by JWST. Relative bulk motions between tracers introduce an additional systematic uncertainty in $v_L$.

\subsection{Polaris: Herschel dust emission}

\citet{Miville2010} measure the dust-emission power spectrum of the Polaris Flare using Herschel/SPIRE observations at $250$, $350$, and $500\,\mu\mathrm m$. After removing bright point sources and correcting for instrumental noise and the telescope beam, they fit $P_{\rm sky}(k)=Ak^\beta+P_0$, where $P_0$ accounts for unresolved sources and the cosmic infrared background. Together with larger-scale IRAS observations at $100\,\mu\mathrm m$, they find a single power law with $\beta=-2.7\pm0.1$ spanning $30''$--$8^\circ$. Assuming a nearly uniform dust temperature and well-mixed dust and gas, we infer $\alpha_\rho=\beta+2=-0.7\pm0.1$ (\autoref{fig:alpha_rho}). The vertical error bar excludes systematic uncertainties associated with the tracer and projection.

We estimate the large-scale $\mathcal M$ of the Polaris Flare using the CfA $^{12}\mathrm{CO}(J=1\rightarrow0)$ observations analyzed by \citet{Ossenkopf2002}. The spatially averaged line profile has a velocity dispersion $\sigma_{\rm los}=2.3\,\mathrm{km\,s^{-1}}$ (their Table~1). Assuming isotropy and adopting their isothermal sound speed $c_s=0.2\,\mathrm{km\,s^{-1}}$ at $T=10\,\mathrm K$, we obtain $\mathcal M=\sqrt{3}\sigma_{\rm los}/c_s\simeq20$. Using the dispersion of the line centroids, $1.6\,\mathrm{km\,s^{-1}}$, yields $\mathcal M\simeq14$. The horizontal segment in \autoref{fig:alpha_rho} spans these two estimates, with the star at the value inferred from the mean line profile. Both estimates characterize the parent cloud, since the CO observations extend beyond the $2.8^\circ\times3.1^\circ$ Herschel field. Temperature, optical-depth broadening, and velocity anisotropy introduce additional systematic uncertainties.

\end{document}